\documentclass[journal]{IEEEtran}
\usepackage{amsmath,amsfonts}
\usepackage{algorithmic}
\usepackage{array}
\usepackage[caption=false,font=normalsize,labelfont=sf,textfont=sf]{subfig}
\usepackage{textcomp}
\usepackage{stfloats}
\usepackage{url}
\usepackage{verbatim}
\usepackage{graphicx}
\usepackage{xcolor}
\usepackage{threeparttable}
\def\BibTeX{{\rm B\kern-.05em{\sc i\kern-.025em b}\kern-.08em
    T\kern-.1667em\lower.7ex\hbox{E}\kern-.125emX}}
\usepackage{balance}
\usepackage{amssymb}
\usepackage{bm}
\usepackage{epstopdf}
\usepackage{eso-pic}

\newtheorem{lemma}{Lemma}

\begin{document}
\AddToShipoutPictureFG*{%
    \AtPageUpperLeft{%
        \put(\LenToUnit{0.5\paperwidth},\LenToUnit{-5mm}){%
            \makebox[0pt][c]{%
                \raisebox{-\height}[0pt][0pt]{%
                    \parbox{\textwidth}{%
                        \normalfont\scriptsize
                        \centering
                        This paper has been accepted for publication
                        in IEEE Wireless Communications Letters.

                        \vspace{2pt}

                        \centering
                        \copyright~2026 IEEE.
                        Personal use of this material is permitted.
                        Permission from IEEE must be obtained for all
                        other uses, in any current or future media,
                        including reprinting/republishing this material
                        for advertising or promotional purposes,
                        creating new collective works, for resale or
                        redistribution to servers or lists, or reuse
                        of any copyrighted component of this work
                        in other works.
                    }%
                }%
            }%
        }%
    }%
}
\title{Lightweight Receiver Screening for Power-Based GNSS RFI Localization With Low-Cost Receiver Networks}
\author{Halim~Lee, Argyris Kriezis, Yu-Hsuan Chen, Dongchan Min, Juan Blanch, Sherman Lo,  and Todd Walter,~\IEEEmembership{Member,~IEEE}%
%\thanks{Received July 00, 2026; }
\thanks{The authors gratefully acknowledge support from The Aerospace Corporation, CARNATIONS, and the FAA. The authors also acknowledge the use of a large language model (LLM) solely for language editing and proofreading.
\textit{(Corresponding author: Halim Lee.)}}
\thanks{The authors are with Stanford University, Stanford, CA 94305-6104 USA (e-mail: halimlee@stanford.edu; akriezis@stanford.edu; shinge@stanford.edu; dcmin@stanford.edu; blanch@stanford.edu; daedalus@stanford.edu; twalter@stanford.edu).}
}

\maketitle

\begin{abstract}
Global navigation satellite system (GNSS) radio-frequency interference (RFI), including jamming and spoofing, has become an increasing threat, creating a need for reliable situational awareness. Power-based localization with low-cost GNSS receivers offers a scalable monitoring approach, but receiver-dependent power biases can significantly degrade localization accuracy. This letter proposes a lightweight pre-localization receiver screening method for power-based GNSS RFI localization in standoff monitoring scenarios where a conservative lower bound on the RFI source-to-network distance is available. Using this distance bound, we derive geometry-induced differential received signal strength bounds and propagate them to receiver-level thresholds through a sparse receiver graph. Receivers whose relative power deviations exceed these thresholds are excluded before localization. Experiments with real Jammertest 2025 GNSS RFI measurements demonstrate improved 3-D localization accuracy over the considered baselines in the evaluated scenarios. The screening step incurs negligible computational overhead, providing a pre-localization front end for GNSS RFI monitoring deployments with a known standoff-distance constraint.
\end{abstract}


\section{Introduction}
\IEEEPARstart{T}{he} International Air Transport Association reported that global navigation satellite system (GNSS) interference rates increased by 175\% between 2023 and 2024, while spoofing incidents increased by 500\%~\cite{IATA2024}.
Since GNSS provides essential positioning, navigation, and timing services for civilian critical infrastructure, reliable situational awareness of GNSS interference has become an urgent operational need.

Owing to their scalability and low deployment cost, networks of low-cost
GNSS receivers have been explored for monitoring and localizing regional
jamming and spoofing sources~\cite{Kriezis2025:GNSS, Kriezis2026:Power}.
Received-power measurements are attractive for this purpose because they
can be exploited in both jamming and spoofing scenarios without tight time
synchronization or specialized array hardware. In practice, however,
received-power measurements from low-cost receivers are often biased by
non-line-of-sight (NLOS) propagation, angle-dependent antenna-gain
uncertainty, receiver front-end saturation, and other uncorrected
receiver-dependent effects. 

Existing approaches to biased received-power measurements can be broadly grouped into exclusion-based and robust-estimation methods. One class of exclusion-based methods identifies unreliable links from received signal strength (RSS) time-series statistics using machine-learning or statistical tests~\cite{Xiao2015:Non}. However, these methods require labeled data for line-of-sight (LOS)/NLOS classification, which is difficult to obtain for real GNSS radio-frequency interference (RFI) events. Moreover, receiver-dependent biases from antenna-gain uncertainty, front-end saturation, or other uncorrected effects may appear as nearly constant power offsets, rather than as the stochastic RSS variations typically targeted by LOS/NLOS classifiers. Another exclusion-based approach in~\cite{Kriezis2026:Power} applies $\chi^2$ consistency testing and iterative receiver exclusion to localization residuals within a grid-search localization framework. While well suited to post-localization consistency checking, this approach performs receiver rejection in the position domain and requires repeated localization trials.

Robust-estimation methods instead incorporate biased measurements into the localization model by treating NLOS bias as a bounded nuisance term. The resulting nonconvex problem is made tractable through generalized trust-region subproblem reformulations~\cite{Tomic2019:Robust} or convex relaxations such as semidefinite programming~\cite{Sun2021:Robust} and second-order cone programming~\cite{Katwe2021:Robust}. These methods can improve robustness, but they require a priori or calibration-based upper bounds on the bias magnitude, which are difficult to specify in practice for low-cost GNSS receiver networks because biases can vary across receivers and interference events. Moreover, while prior studies often model NLOS bias as one-sided (i.e., as reducing the received-power measurement), the residual receiver-dependent power offsets considered here can also model increases in the measured power, for example due to antenna-gain uncertainty.
More broadly, fault-aware localization~\cite{Wu24:Exploit} and direction-of-arrival estimation~\cite{Tian26:Hybrid} exploit high-dimensional or spatial measurements, whereas the present method operates only on scalar received-power measurements from low-cost GNSS receivers.

In this letter, we propose a computationally efficient biased-receiver screening method for power-based GNSS RFI localization. A key assumption is a lower bound on the RFI source-to-network distance, which aligns with the operational setting of border-area monitoring: receivers are deployed on the protected side, while interference is expected to originate outside the monitored network. Based on this assumption, we derive distance-dependent differential received signal strength (DRSS) bounds that characterize the maximum power difference explainable by source-receiver geometry alone. These bounds are propagated to receiver-level bias thresholds, enabling biased receivers to be screened before localization without labeled data, repeated grid-search trials, or prior knowledge of receiver-specific bias magnitudes. We validate the proposed method using real GNSS RFI measurements collected during Jammertest 2025, a field campaign conducted in Norway.

\section{Problem Statement}

Consider a network of $N$ low-cost GNSS receivers with known three-dimensional positions $\{\mathbf r_i\}_{i=1}^N$. Let $\mathbf x$ denote the unknown RFI source position, and let $d_i=\|\mathbf x-\mathbf r_i\|_2$ be the source-to-receiver distance.
The received power at receiver $i$ is modeled in dB as
\begin{equation}
P_i = P_0 - 10\beta \log_{10}\left(\frac{d_i}{d_0}\right)
+ b_i + n_i ,
\label{eq:bias_rss_model}
\end{equation}
where $P_0$ absorbs the transmit power and common power offsets; $\beta$ is the path-loss exponent, assumed known and set to $\beta=2$ throughout this letter; $d_0$ is the reference distance, set to $d_0=1\,\mathrm{m}$ without loss of generality; $b_i$ is a receiver-specific residual bias; and $n_i$ is measurement noise.

Joint estimation of $\mathbf{x}$ and all receiver biases is not solvable. For a single measurement epoch, Eq.~\eqref{eq:bias_rss_model} provides $N$ equations, whereas the unknowns include $\mathbf x$, $P_0$, and $\{b_i\}_{i=1}^N$, giving $N+4$ unknowns. This letter therefore focuses on pre-localization screening: finding a receiver subset $\mathcal K$ whose measurements are consistent with the distance-dependent propagation term in Eq.~\eqref{eq:bias_rss_model}, while excluding receivers whose offsets cannot be explained by source-receiver geometry.

\section{Proposed Method}
\label{sec:method}

This section presents the proposed pre-localization receiver screening method. Starting from the biased RSS model in Eq.~\eqref{eq:bias_rss_model}, we first form pairwise differences of the received-power measurements (i.e., DRSS) to eliminate the unknown common power term. We then derive a geometry-induced upper bound on the distance-dependent DRSS term and propagate this pairwise bound to receiver-level screening thresholds.

\subsection{DRSS Observation Model}
\label{subsec:drss}

For receiver screening, measurements are collected over a short time window $\mathcal T$, during which $\mathbf x$ and $\{b_i\}_{i=1}^N$ are treated as quasi-static while $P_0(t)$ and $n_i(t)$ may vary with time. For receiver pair $(i,j)$ and epoch $t\in\mathcal T$, define the DRSS
measurement as $\Delta P_{ij}(t) = P_i(t)-P_j(t).$
Applying Eq.~\eqref{eq:bias_rss_model} at each epoch, the common term $P_0(t)$ is eliminated,
and the DRSS model becomes
\begin{equation}
\Delta P_{ij}(t)
=
\ell_{ij}(\mathbf x)
+
(b_i-b_j)
+
n_{ij}(t),
\label{eq:drss_model}
\end{equation}
where
$
\ell_{ij}(\mathbf x)
=
-10\beta\log_{10}
\left(
\frac{d_i(\mathbf x)}{d_j(\mathbf x)}
\right)
\label{eq:drss_distance_term}
$
is the distance-dependent DRSS term, and
$n_{ij}(t)=n_i(t)-n_j(t)$ is the differential noise. To reduce the impact
of noise and short-term fluctuations, we aggregate DRSS measurements over
the time window $\mathcal T$ using the median:
$
\hat y_{ij}
=
\operatorname{median}_{t\in\mathcal T}
\Delta P_{ij}(t).
$
Thus,
$
\hat y_{ij}
\approx
\ell_{ij}(\mathbf x)+(b_i-b_j).
$

\subsection{Geometry-Induced DRSS Bound}
\label{subsec:drss_bound}

The proposed screening method is based on bounding the maximum DRSS
variation that can be caused by source-receiver geometry. Let $R_{\min}$ denote a prescribed lower bound on the distance between the RFI source and the selected receiver pairs, determined from the monitoring scenario, e.g., the expected distance from the receiver network to a border or protected boundary. For pair
$(i,j)$, define
\begin{equation}
\mathbf r_{ij,0}
=
\frac{\mathbf r_i+\mathbf r_j}{2},\quad
s_{ij}
=
\|\mathbf r_i-\mathbf r_j\|_2,\quad
R_{ij}
=
\|\mathbf x-\mathbf r_{ij,0}\|_2 ,
\end{equation}
where $\mathbf r_{ij,0}$ is the pair midpoint, $s_{ij}$ is the receiver
baseline, and $R_{ij}$ is the source distance from the pair midpoint. For
selected receiver pairs, we assume
\begin{equation}
R_{ij}\ge R_{\min},\qquad R_{\min}>\frac{s_{ij}}{2}.
\label{eq:rmin_assumption}
\end{equation}

\begin{lemma}[Geometry-induced DRSS bound]
\label{lem:drss_bound}
Under Eq.~\eqref{eq:rmin_assumption}, the distance-dependent DRSS term
satisfies
\begin{equation}
|\ell_{ij}(\mathbf x)|\le \theta_{ij},
\label{eq:ell_bound}
\end{equation}
where
\begin{equation}
\theta_{ij}
=
10\beta
\log_{10}
\left(
\frac{R_{\min}+s_{ij}/2}
     {R_{\min}-s_{ij}/2}
\right).
\label{eq:theta_exact}
\end{equation}
\end{lemma}

\textit{Proof:}
By the triangle inequality,
$
R_{ij}-\frac{s_{ij}}{2}
\le
d_i(\mathbf x),\,d_j(\mathbf x)
\le
R_{ij}+\frac{s_{ij}}{2}.
$
Hence both $d_i(\mathbf x)/d_j(\mathbf x)$ and
$d_j(\mathbf x)/d_i(\mathbf x)$ are upper bounded by
$
\frac{R_{ij}+s_{ij}/2}{R_{ij}-s_{ij}/2}.
$
Since this ratio decreases with $R_{ij}$ for $R_{ij}>s_{ij}/2$, applying
$R_{ij}\ge R_{\min}$ gives Eq.~\eqref{eq:ell_bound}. \hfill\IEEEQED

For short baselines relative to the minimum source distance, i.e., $s_{ij}/(2R_{\min})\ll 1$, Eq.~\eqref{eq:theta_exact} admits the first-order approximation
$
\theta_{ij}
\approx
\frac{10\beta}{\ln 10}
\frac{s_{ij}}{R_{\min}}.
\label{eq:theta_first_order}
$
This shows that the geometry-induced DRSS bound increases approximately linearly with receiver baseline length and decreases inversely with $R_{\min}$, motivating the selection of short-baseline edges for the screening graph construction described in Section \ref{subsec:screening}.

\subsection{Receiver-Level Screening}
\label{subsec:screening}

The bound in Eq.~\eqref{eq:theta_exact} is pairwise, whereas receiver
screening must be performed at the receiver level. We construct a connected sparse receiver graph $\mathcal G=(\mathcal V,\mathcal E)$
from $k$-nearest-neighbor receiver pairs satisfying $s_{ij}\le s_{\max}$,
where $s_{\max}$ is the maximum allowable baseline length; the shortest
additional edges are added if needed to ensure connectivity.

Collect the pairwise DRSS observations as
$
\hat{\mathbf y}
=
[\hat y_{ij}]_{(i,j)\in\mathcal E}.
$
Let $\mathbf H\in\mathbb R^{|\mathcal E|\times N}$ be the incidence
matrix of the selected receiver graph, whose row for pair $(i,j)$ has
$+1$ in column $i$, $-1$ in column $j$, and zeros elsewhere. We estimate
a receiver-level relative power-deviation vector
$\mathbf q=[q_1,\ldots,q_N]^T$ from
$
\hat{\mathbf y}\approx \mathbf H\mathbf q.
$
Since only pairwise differences are observed, $\mathbf q$ is identifiable
only up to an additive constant. We fix this gauge by selecting a
reference receiver
\begin{equation}
r^\star
=
\arg\max_i
\operatorname{median}_{t\in\mathcal T} P_i(t),
\label{eq:ref_receiver}
\end{equation}
and estimating all receiver-level deviations relative to this reference.

Let $\mathbf H_{-r^\star}$ denote the incidence matrix obtained by
removing the column corresponding to receiver $r^\star$ from
$\mathbf H$, and let $\mathbf q_{-r^\star}$ collect the entries of
$\mathbf q$ except $q_{r^\star}$. Since the receiver graph is connected,
$\mathbf H_{-r^\star}^{T}\mathbf H_{-r^\star}$ is nonsingular. We
estimate the relative receiver-level deviations by solving
$
\hat{\mathbf q}_{-r^\star}
=
\arg\min_{\mathbf q_{-r^\star}}
\left\|
\hat{\mathbf y}
-
\mathbf H_{-r^\star}\mathbf q_{-r^\star}
\right\|_2^2 .
\label{eq:q_ls}
$
The closed-form solution is
\begin{equation}
\hat{\mathbf q}_{-r^\star}
=
\mathbf L_{-r^\star}\hat{\mathbf y},
\quad
\mathbf L_{-r^\star}
=
\left(
\mathbf H_{-r^\star}^{T}\mathbf H_{-r^\star}
\right)^{-1}
\mathbf H_{-r^\star}^{T}.
\label{eq:q_solution}
\end{equation}
The full vector $\hat{\mathbf q}$ is obtained by inserting
$\hat q_{r^\star}=0$. The quantity $\hat q_i$ is therefore interpreted
as a relative receiver-level power deviation.

To derive the corresponding receiver-level screening thresholds, collect the pairwise DRSS bounds as
$
\boldsymbol{\theta}
=
[\theta_{ij}]_{(i,j)\in\mathcal E},
$
and let
$\boldsymbol{\ell}=[\ell_{ij}(\mathbf x)]_{(i,j)\in\mathcal E}$.
From Eq.~\eqref{eq:q_solution}, the receiver-level deviation induced by the
distance-dependent DRSS term alone satisfies
\begin{equation}
|\mathbf q_{\rm geom}|
=
|\mathbf L_{-r^\star}\boldsymbol{\ell}|
\le
|\mathbf L_{-r^\star}|\,|\boldsymbol{\ell}|
\le
|\mathbf L_{-r^\star}|\boldsymbol{\theta}.
\label{eq:q_bound}
\end{equation}
We therefore define receiver-level thresholds as
\begin{equation}
\boldsymbol{\tau}_{-r^\star}
=
|\mathbf L_{-r^\star}|\boldsymbol{\theta}.
\label{eq:tau_def}
\end{equation}
The threshold $\tau_i$ represents the largest relative power deviation of
receiver $i$ that can be attributed to source-receiver geometry under the
assumed source-to-network distance bound $R_{\min}$.

Finally, each receiver $i$ with $i\ne r^\star$ is excluded if
$
|\hat q_i|>\tau_i.
$
Thus, the screening rule removes only receivers whose relative power deviations exceed the maximum deviation explainable by source-receiver geometry under the assumed distance bound.

\subsection{Localization With Retained Receivers}
\label{subsec:localization}

Let $\mathcal K$ denote the retained receiver set after screening. In the localization step, $P_i$ denotes the time-window aggregated received power at receiver $i$. For a candidate RFI source position $\mathbf x$, define the path-loss-compensated power
\begin{equation}
z_i(\mathbf x)
=
P_i
+
10\beta
\log_{10}
\left(
\frac{\|\mathbf x-\mathbf r_i\|_2}{d_0}
\right),
\qquad i\in\mathcal K .
\label{eq:z_def}
\end{equation}
For a correct candidate position, the path-loss compensation in Eq.~\eqref{eq:z_def} makes $z_i(\mathbf x)$ approximately common across the retained receivers. For a fixed candidate $\mathbf x$, the unknown common power term is estimated by the least-squares fit
\begin{equation}
\hat P_0(\mathbf x)
=
\arg\min_{P_0}
\sum_{i\in\mathcal K}
\left(
z_i(\mathbf x)-P_0
\right)^2
=
\frac{1}{|\mathcal K|}
\sum_{i\in\mathcal K}
z_i(\mathbf x).
\label{eq:p0_hat}
\end{equation}
The localization cost is then defined as
$
J(\mathbf x)
=
\sum_{i\in\mathcal K}
\left(
z_i(\mathbf x)-\hat P_0(\mathbf x)
\right)^2 .
\label{eq:localization_cost}
$
The RFI source estimate is obtained by
$
\hat{\mathbf x}
=
\arg\min_{\mathbf x\in\Omega}
J(\mathbf x),
\label{eq:x_hat}
$
where $\Omega$ is the feasible three-dimensional search region. In the grid search, candidate positions whose distance to any retained receiver was smaller than $R_{\min}$ are excluded, consistent with the minimum source-to-network distance assumption used for screening. In implementation, this optimization is solved by a coarse 3-D grid search, followed by local least-squares refinement initialized from the best grid candidates.

\section{Experimental Evaluation}

\subsection{Experimental Setup}
\label{subsec:exp_setup}

\begin{figure}[tbp]
\centering
\includegraphics[width=\linewidth]{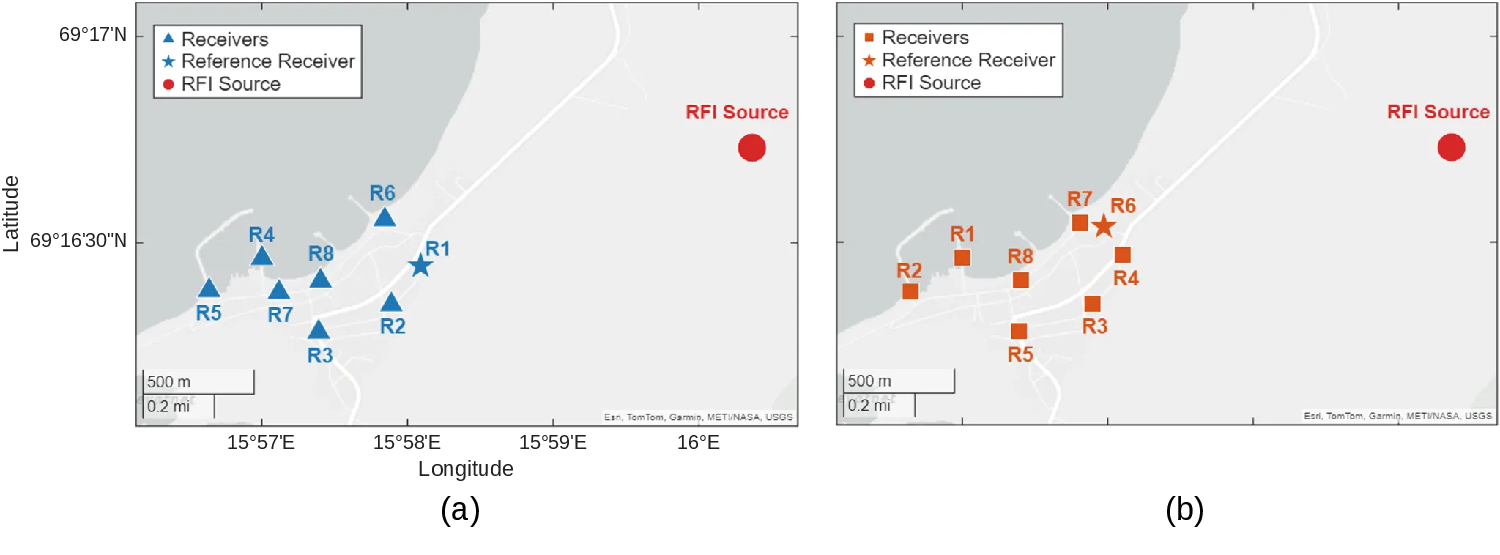}
\caption{Receiver deployments and RFI source locations used in the Jammertest 2025 evaluation: (a) September 15 and (b) September 16. Receivers marked with a star denote the reference receiver $r^\star$
selected by Eq.~(\ref{eq:ref_receiver}) in the majority of measurement windows.}
\label{fig:rx_geometry}
\end{figure}

The proposed method was evaluated using real GNSS RFI measurements collected during Jammertest 2025 in Bleik, Norway~\cite{Gerrard2026:Jammertest}. Two receiver deployments were used, as shown in Fig.~\ref{fig:rx_geometry}. Fig.~\ref{fig:rx_geometry}(a) and Fig.~\ref{fig:rx_geometry}(b) correspond to the September 15 and September 16 deployments, respectively. The stars in Fig.~\ref{fig:rx_geometry} indicate the receivers most frequently selected as the reference receiver $r^\star$ in Eq.~(\ref{eq:ref_receiver}): R1 was selected in 94.0\% of the September~15 windows and R6 in 98.5\% of the September~16 windows, with R2 (6.0\%) and R4 (1.5\%) selected otherwise. The receiver network consisted of low-cost commercial off-the-shelf GNSS receivers, including u-blox ZED-F9P and ZED-X20P receivers. Received-power measurements were extracted from u-blox UBX-MON-SPAN messages following~\cite{Kriezis2025:GNSS}, using GPS L1 C/A power density values in dBW/Hz. The evaluated events in Table~\ref{tab:rfi_events} include jamming and meaconing signals, where meaconing is a form of spoofing that records and rebroadcasts GNSS signals.

\begin{table}[tbp]
\centering
\caption{Jammertest 2025 RFI events used for evaluation.}
\label{tab:rfi_events}
\begin{tabular}{c c c c c}
\hline
Date & Time & RFI event & Power \\
\hline
09/15 & 12:50--13:00 & Frequency-sweep jamming & 50 W \\
09/15 & 13:15--13:25 & Frequency-sweep jamming & 50 W \\
09/15 & 13:40--13:50 & PRN jamming & 50 W \\
09/15 & 14:05--14:15 & PRN jamming & 50 W \\
09/16 & 10:05--10:31 & Meaconing with alternating receivers & 10 W \\
09/16 & 10:41--10:55 & Meaconing with alternating receivers & 10 W \\
09/16 & 12:00--12:28 & Meaconing with alternating receivers & 10 W \\
\hline
\end{tabular}
\end{table}

The distances from the receiver-network centroid to the RFI source were approximately 2.1~km and 2.0~km on September 15 and September 16, respectively. We set $R_{\min}=1.2~\mathrm{km}$ as a lower bound, reflecting the standoff monitoring geometry in which the receiver network was deployed in the town and the RFI source was located in the surrounding mountainous area. The measurement aggregation window was set to $T=20$ epochs. The receiver graph for DRSS screening was constructed using $k=3$ nearest neighbors, retaining edges with $s_{ij}\leq s_{\max}=150~\mathrm{m}$ and adding the shortest necessary edges to ensure graph connectivity.

Localization was performed in a local east-north-up coordinate frame. The 3-D search region was centered at the receiver-network centroid and extended $\pm 2.5~\mathrm{km}$ in both the east and north directions. Motivated by the use of terrain information in~\cite{Kriezis2026:Power}, the vertical search range was constrained using the ASTER digital elevation model, allowing the source antenna to lie up to 100~m above the local ground level. A coarse 3-D grid search was first performed with 50~m horizontal spacing and 20~m vertical spacing. The best 15 grid candidates were then used to initialize local least-squares refinement.

\subsection{Localization Performance}
\label{subsec:loc_perf}

\begin{figure}[t]
\centering
\includegraphics[width=0.75\linewidth]{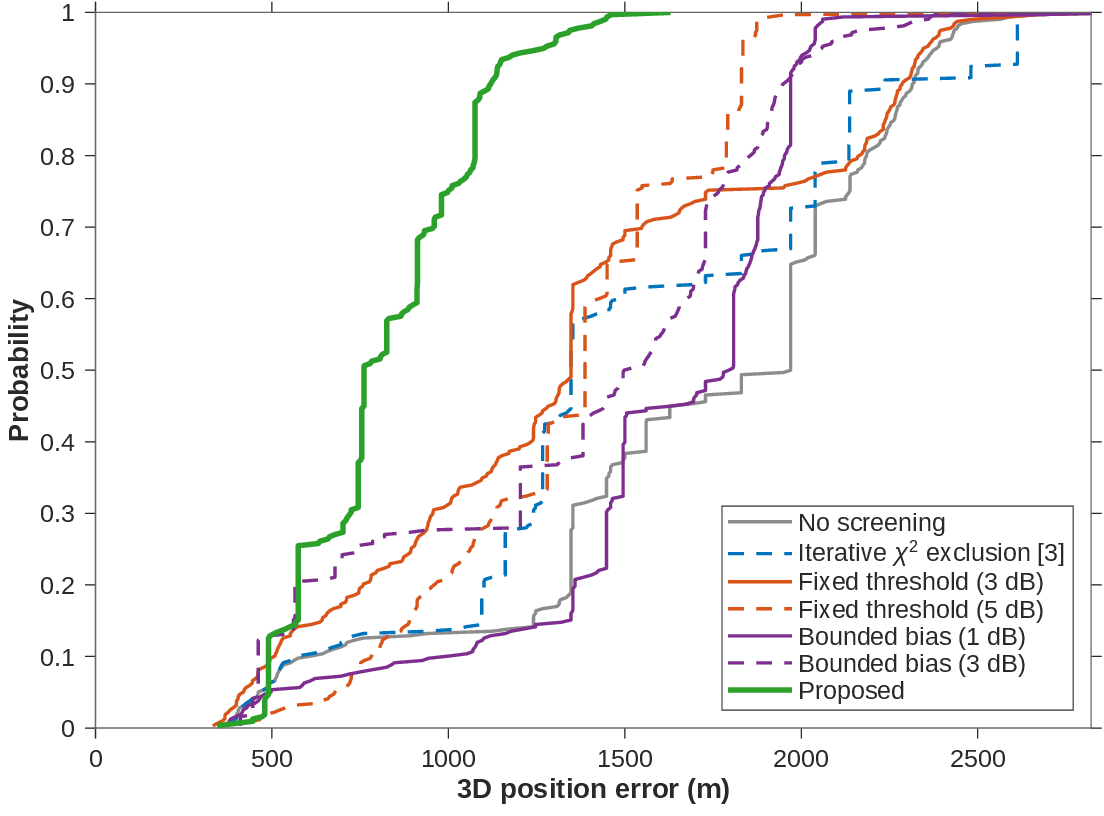}
\caption{Empirical CDF of 3-D localization error for the evaluated methods.}
\label{fig:loc_cdf}
\end{figure}

\textbf{Overall localization accuracy:}
We compare the proposed geometry-aware screening method with several baselines: localization without receiver screening, the iterative $\chi^2$ receiver-exclusion method of~\cite{Kriezis2026:Power}, fixed-threshold screening, and fixed bias-bound baselines. Fig.~\ref{fig:loc_cdf} shows the empirical cumulative distribution function (CDF) of the 3-D localization error, while Table~\ref{tab:err} summarizes the mean, median, and 95th-percentile horizontal, vertical, and 3-D errors over 318 localization windows. The proposed method achieves the lowest 3-D error across all three metrics, with the improvement driven primarily by the horizontal component. In contrast, the vertical errors remain similar across methods, as the predominantly ground-level receiver deployment provides limited geometric diversity for source-height estimation.

\begin{table*}[t]
\centering
\caption{Localization error and median computational runtime on real
Jammertest 2025 GNSS RFI measurements.}
\label{tab:err}
\setlength{\tabcolsep}{5pt}

\begin{threeparttable}
\begin{tabular}{lccccccccc|cc}
\hline
& \multicolumn{3}{c}{Horizontal (m)}
& \multicolumn{3}{c}{Vertical (m)}
& \multicolumn{3}{c}{3-D (m)}
& \multicolumn{2}{c}{Median runtime (ms)} \\
\cline{2-4}\cline{5-7}\cline{8-10}\cline{11-12}
Method
& Mean & Median & P95
& Mean & Median & P95
& Mean & Median & P95
& Screening & Localization \\
\hline
No screening
& 1645.8 & 1960.6 & 2363.4
& 256.5 & 333.4 & 376.9
& 1685.2 & 1969.8 & 2387.5
& -- & 231.94 \\

Iterative $\chi^2$ exclusion~\cite{Kriezis2026:Power}
& 1463.6 & 1299.4 & 2587.9
& 294.1 & 336.9 & 376.9
& 1512.4 & 1347.5 & 2612.4
& \multicolumn{2}{c}{448.99\tnote{$\dagger$}} \\

Fixed threshold, 3 dB
& 1303.9 & 1299.4 & 2330.0
& 312.6 & 354.3 & 376.9
& 1358.1 & 1347.5 & 2353.9
& 0.584 & 234.30 \\

Fixed threshold, 5 dB
& 1306.3 & 1340.3 & 1799.4
& 267.0 & 336.9 & 356.9
& 1336.3 & 1387.0 & 1834.4
& 0.582 & 230.04 \\

Bounded bias, 1 dB
& 1560.5 & 1766.3 & 2008.0
& 256.1 & 350.9 & 376.9
& 1598.0 & 1800.5 & 2026.6
& -- & 311.93 \\

Bounded bias, 3 dB
& 1330.7 & 1468.8 & 2029.1
& 255.2 & 344.1 & 362.0
& 1363.8 & 1509.2 & 2059.8
& -- & 316.94 \\

Proposed
& \textbf{772.0} & \textbf{723.2} & \textbf{1266.1}
& \textbf{250.5} & 341.4 & 376.9
& \textbf{827.1} & \textbf{760.7} & \textbf{1275.6}
& 0.582 & 231.65 \\
\hline
\end{tabular}

\begin{tablenotes}[flushleft]
\footnotesize
\item[$\dagger$] Receiver exclusion is performed through repeated localization; the joint runtime is reported.
\end{tablenotes}
\end{threeparttable}
\end{table*}

\textbf{Comparison with fixed thresholds:}
To evaluate the benefit of receiver-dependent thresholding, we compare the proposed thresholds in Eq.~\eqref{eq:tau_def} with fixed global thresholds of 3~dB and 5~dB applied to all receivers. The fixed-threshold baselines improve over the no-screening case, confirming that excluding large receiver-level deviations is beneficial. However, their performance depends on the chosen global threshold: a smaller threshold can remove useful receivers, whereas a larger threshold can retain biased receivers.
The proposed method avoids this global threshold selection by adapting the threshold to receiver geometry.

\textbf{Comparison with fixed bias-bound baselines:}
Motivated by robust localization methods that model bias as a bounded nuisance parameter~\cite{Tomic2019:Robust}-\cite{Katwe2021:Robust}, we evaluate baselines that use fixed global bias bounds. Rather than adopting a particular reformulated estimator, we use the same 3-D grid-search and local-refinement backend for all methods. This keeps the comparison focused on the effect of bias-bound selection under the same localization model.

For a fixed candidate $(\mathbf x,P_0)$, let $e_i=z_i(\mathbf x)-P_0$. The fixed-bound residual criterion is
$\phi_B(e_i)
=
\min_{0\le b_i\le B}
(e_i+b_i)^2,
$
where the same global bias bound $B$ is applied to all receivers. We report the cases $B=1$~dB and $B=3$~dB, which gave the best performance among the tested fixed-bound values. These baselines show that bounded-bias residual modeling can improve localization when the global bound is well chosen, but their performance remains sensitive to this bound. In the evaluated GNSS RFI scenarios, the proposed screening method achieved lower localization errors than these fixed-bound baselines, indicating that geometry-aware receiver-level screening was better suited to the considered deployment geometry than a single global bias bound.

\textbf{Comparison with the iterative $\chi^2$ exclusion method of~\cite{Kriezis2026:Power}:}
We implement the iterative receiver-exclusion procedure of~\cite{Kriezis2026:Power}, which applies a $\chi^2$ consistency test to localization residuals and repeatedly removes inconsistent receivers. We adapt its terrain-constrained 2-D localization implementation to the 3-D localization model used in this letter, using $|\mathcal{A}|-4$ degrees of freedom for receiver set $\mathcal{A}$. Because the method of~\cite{Kriezis2026:Power} performs receiver exclusion through repeated localization and consistency testing, biased receivers can influence the localization objective before being removed. The proposed method instead screens receivers before localization, leading to lower median and tail errors in Fig.~\ref{fig:loc_cdf} and Table~\ref{tab:err}.

\subsection{Sensitivity to $R_{\min}$ and Failure Modes}\label{subsec:rmin_sensitivity}

The geometry-induced bound in Eq.~(\ref{eq:ell_bound}) relies on the two conditions in Eq.~(\ref{eq:rmin_assumption}).
To characterize the operating range of the proposed screening method, define $R_{\mathrm{geo}}\triangleq \max_{(i,j)\in\mathcal{E}} s_{ij}/2$ and $R_{\mathrm{true}}\triangleq \min_{(i,j)\in\mathcal{E}} R_{ij}$.
Accordingly, the choice of $R_{\min}$ can be divided into three ranges.

\begin{figure}[tbp]
\centering
\includegraphics[width=0.8\linewidth]{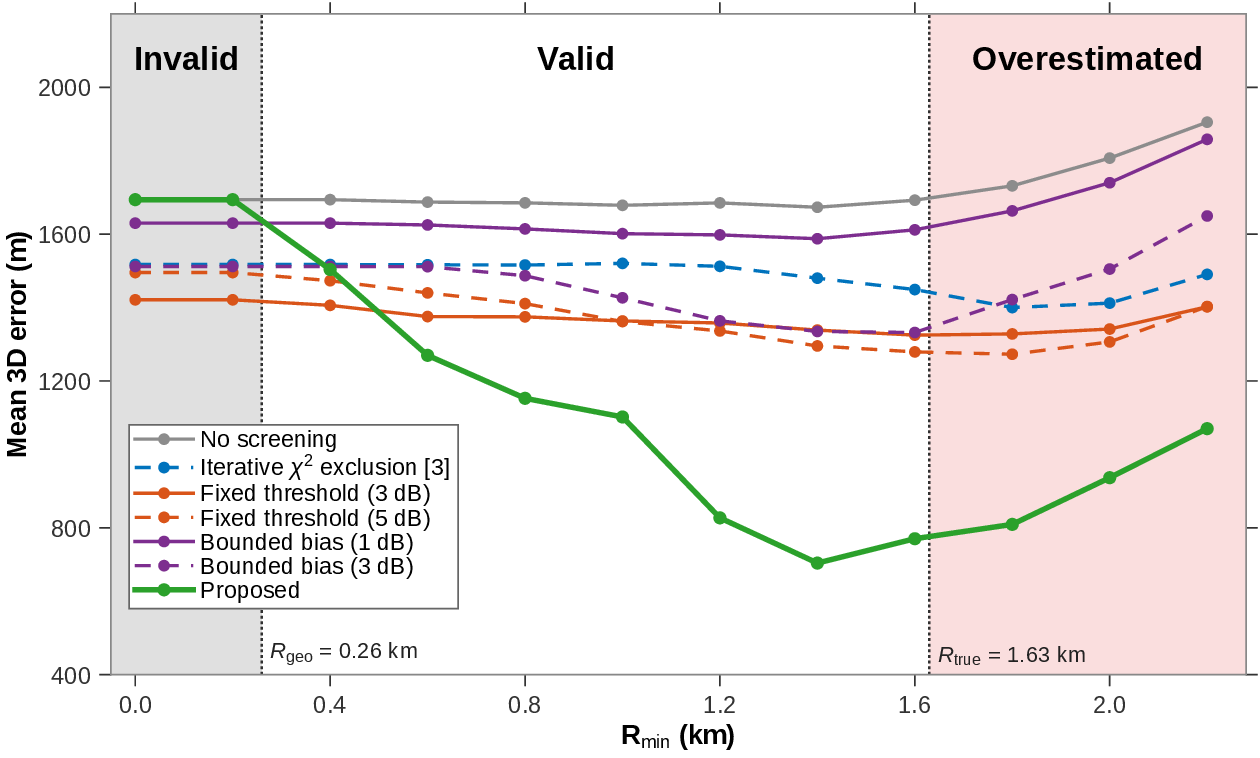}
\caption{Sensitivity of the mean 3-D localization error to the assumed lower bound $R_{\min}$ over the two evaluated days. The dotted lines mark $R_{\mathrm{geo}}=0.26$~km and $R_{\mathrm{true}}=1.63$~km for the evaluated deployments, separating the invalid, valid, and overestimated operating ranges.}
\label{fig:rmin_sensitivity}
\end{figure}

\textbf{Invalid range ($\bm{R_{\min}\leq R_{\mathrm{geo}}}$):}
The second condition in Eq.~(\ref{eq:rmin_assumption}) fails for at least one selected edge, yielding $R_{\min}-s_{ij}/2\leq0$ in Eq.~(\ref{eq:theta_exact}); the bound diverges at zero and is undefined for a negative denominator. Since $R_{\mathrm{geo}}$ depends only on the receiver locations, this range can be identified a priori. Screening is disabled, and the method coincides with localization without receiver screening, as shown in Fig.~\ref{fig:rmin_sensitivity}.

\textbf{Valid range ($\bm{R_{\mathrm{geo}}<R_{\min}\leq R_{\mathrm{true}}}$):}
Both conditions in Eq.~(\ref{eq:rmin_assumption}) are satisfied for all selected edges, so the geometry-induced DRSS bounds remain valid.
Increasing $R_{\min}$ tightens the bounds in Eqs.~\eqref{eq:theta_exact} and~\eqref{eq:tau_def}, making the screening more selective. A smaller, more conservative $R_{\min}$ retains more biased receivers, whereas a larger value may discard informative ones. The resulting localization error is therefore not necessarily monotonic. In Fig.~\ref{fig:rmin_sensitivity}, the lowest mean error occurs at $R_{\min}=1.4~\mathrm{km}$, illustrating this trade-off.

\textbf{Overestimated range ($\bm{R_{\min}>R_{\mathrm{true}}}$):}
The first condition in Eq.~(\ref{eq:rmin_assumption}) is violated for at least one receiver pair. Consequently, the guarantee in Eq.~(\ref{eq:ell_bound}) no longer holds for that pair, and the resulting thresholds may become overly restrictive, leading to more aggressive receiver screening and potentially excluding informative receivers. Nevertheless, the proposed method remains below all considered baselines over the tested range, indicating robustness to moderate mismatch in $R_{\min}$.

\subsection{Computational Cost}
\label{subsec:complexity}
For the proposed method, $|\mathcal E|=O(kN)$ because the receiver graph is sparse, yielding a screening complexity of $O(kNT+N^3)$. In typical GNSS RFI monitoring deployments, $N$ is expected to be on the order of tens of receivers or fewer, so the $O(N^3)$ least-squares step remains minor.
Let $G$ denote the number of grid-search candidates and $\bar K$ the average number of receivers retained after screening. Localization without receiver screening has complexity $O(GN)$, whereas localization after the proposed or fixed-threshold screening has complexity $O(G\bar K)$. The fixed bias-bound baselines also have $O(GN)$ localization complexity,
with additional bounded-bias residual evaluation at each grid candidate. In contrast, the iterative exclusion \cite{Kriezis2026:Power} performs receiver exclusion through repeated grid-search localization, resulting in $O(IG\bar N)$ complexity, where $I$ and $\bar N$ denote the number of exclusion iterations and the average number of active receivers,
respectively.

Runtime was measured in MATLAB on an Intel(R) Core(TM) i7-10700K desktop with 64~GB RAM, with grid-search localization parallelized using \texttt{parfor}. The median runtimes are reported in Table~\ref{tab:err}. The proposed screening step required only 0.582 ms, while its subsequent localization required 231.65 ms, for a total runtime of 232.23 ms. The iterative receiver-exclusion method of~\cite{Kriezis2026:Power}, which performs receiver exclusion through repeated localization, required 448.99 ms jointly. These results show that the proposed screening introduces negligible additional overhead while substantially reducing the total runtime relative to iterative receiver exclusion.

\section{Conclusion}
This letter addressed receiver-dependent power biases in low-cost GNSS RFI localization using a lightweight pre-localization receiver screening method. The proposed method uses the minimum source-to-network distance assumption to translate geometric limits on DRSS into receiver-level thresholds on relative power deviations. This yields a simple decision rule for removing receivers whose measurements are inconsistent with the maximum power variation attributable to source-receiver geometry. Experiments with Jammertest 2025 measurements showed improved 3-D localization accuracy over no-screening, fixed-threshold, fixed bias-bound, and iterative receiver-exclusion baselines. The method remained effective over a range of $R_{\min}$ choices, including moderate mismatch in the assumed distance bound, while requiring only sub-millisecond pre-localization screening runtime.

\bibliographystyle{IEEEtran}
\bibliography{mybibfile}

@misc{IATA2024,
  author       = {{International Air Transport Association}},
  title        = {{IATA Releases 2024 Safety Report}},
  howpublished = {Online},
  year         = {2025},
  month        = feb,
  day          = {26},
  url          = {https://www.iata.org/en/pressroom/2025-releases/2025-02-26-01/},
  note         = {Accessed: 2026-04-30}
}

@inproceedings{Kriezis2026:Power,
  author    = {Argyris Kriezis and Juan Blanch and Yu-Hsuan Chen and Dennis Akos and Sherman Lo and Todd Walter},
  title     = {Power-Based {RFI} Localization Using a Network of Unmodified {COTS} {GNSS} Receivers},
  booktitle = {Proc. ION Pacific PNT 2026},
  pages     = {744--755},
  year      = {2026}
}

@article{Kriezis2025:GNSS,
  author        = {Argyris Kriezis and Yu-Hsuan Chen and Dennis Akos and Sherman Lo and Todd Walter},
  title         = {{GNSS} Jamming and Spoofing Monitoring Using Low-Cost {COTS} Receivers},
  journal       = {arXiv preprint},
  year          = {2025},
  eprint        = {2509.13600},
  archivePrefix = {arXiv},
  primaryClass  = {eess.SP},
  doi           = {10.48550/arXiv.2509.13600}
}

@article{Xiao2015:Non,
  author  = {Zhuoling Xiao and Hongkai Wen and Andrew Markham and Niki Trigoni and Phil Blunsom and Jeff Frolik},
  title   = {Non-Line-of-Sight Identification and Mitigation Using Received Signal Strength},
  journal = {IEEE Trans. Wireless Commun.},
  volume  = {14},
  number  = {3},
  pages   = {1689--1702},
  month   = mar,
  year    = {2015},
  doi     = {10.1109/TWC.2014.2372341}
}

@article{Tomic2019:Robust,
  author  = {Slavisa Tomic and Marko Beko},
  title   = {A Robust {NLOS} Bias Mitigation Technique for {RSS-TOA}-Based Target Localization},
  journal = {IEEE Signal Process. Lett.},
  volume  = {26},
  number  = {1},
  pages   = {64--68},
  month   = jan,
  year    = {2019},
  doi     = {10.1109/LSP.2018.2879720}
}

@article{Katwe2021:Robust,
  author  = {Mayur Katwe and Pradnya Ghare and Prabhat Kumar Sharma},
  title   = {Robust {NLOS} Bias Mitigation for Hybrid {RSS-TOA} Based Source Localization Under Unknown Transmission Parameters},
  journal = {IEEE Wireless Commun. Lett.},
  volume  = {10},
  number  = {3},
  pages   = {542--546},
  month   = mar,
  year    = {2021},
  doi     = {10.1109/LWC.2020.3037095}
}

@article{Sun2021:Robust,
  author  = {Yinghao Sun and Shuli Yang and Gang Wang and Hongyang Chen},
  title   = {Robust {RSS}-Based Source Localization With Unknown Model Parameters in Mixed {LOS/NLOS} Environments},
  journal = {IEEE Trans. Veh. Technol.},
  volume  = {70},
  number  = {4},
  pages   = {3926--3931},
  month   = apr,
  year    = {2021},
  doi     = {10.1109/TVT.2021.3064444}
}

@article{Gerrard2026:Jammertest,
  author  = {Nicolai Gerrard and Tor Atle Solend and Anders R{\o}dningsby and {\O}ystein Karlsen and Tomas Levin and Harald Hauglin and Kristian Svartveit and Christian Berg Skjetne and Anders Martin Solberg and Thomas R{\o}dningen and {\O}ystein Borlaug},
  title   = {{Jammertest}: An Open {GNSS} Interference Test Arena to Accelerate the Development of Resilient {GNSS} Applications},
  journal = {Eng. Proc.},
  volume  = {126},
  number  = {1},
  pages   = {20},
  year    = {2026},
  doi     = {10.3390/engproc2026126020}
}

@article{Wu24:Exploit,
  title={Exploit high-dimensional {RIS} information to localization: What is the impact of faulty element?},
  author={Wu, Tuo and Pan, Cunhua and Zhi, Kangda and Ren, Hong and Elkashlan, Maged and Wang, Cheng-Xiang and Schober, Robert and You, Xiao-Hu},
  journal={IEEE J. Sel. Areas Commun.},
  volume={42},
  number={10},
  pages={2803--2819},
  year={2024},
  publisher={IEEE}
}

@article{Tian26:Hybrid,
  title={Hybrid Architecture Gets Fluid: A New Paradigm for Direction-of-arrival Estimation in {6G} Networks},
  author={Tian, Ye and Ren, Jiaji and Wu, Tuo and Liu, Wei and Elkashlan, Maged and Valenti, Matthew C and Al-Dhahir, Naofal and So, Hing Cheung},
  journal={IEEE Trans. Signal Process.},
  year={2026},
  publisher={IEEE}
}

\end{document}